\documentclass[aps, prd, reprint, longbibliography, nofootinbib,superscriptaddress, floatfix]{revtex4-1}

\usepackage{amsmath,amssymb,amsfonts}
\usepackage{bbm}
\usepackage{graphicx}
\usepackage[T1]{fontenc}
\usepackage[utf8]{inputenc}
\usepackage[dvipsnames]{xcolor}
\definecolor{bluecite}{HTML}{0875b7}
\usepackage[colorlinks=true,urlcolor=Emerald,linkcolor=bluecite,citecolor=bluecite]{hyperref}
\usepackage{acronym}
\usepackage[normalem]{ulem}
\usepackage{orcidlink}
\usepackage{slashed}
\usepackage{flushend}

\newacro{QFT}[QFT]{quantum field theory}
\acrodefplural{QFT}{quantum field theories}
\newacro{EFT}[EFT]{effective field theory}
\acrodefplural{EFT}{effective field theories}
\newacro{IR}[IR]{infrared}
\newacro{UV}[UV]{ultraviolet}
\newacro{QG}[QG]{quantum gravity}
\newacro{RG}[RG]{renormalization group}
\newacro{ASQG}[ASQG]{asymptotically safe quantum gravity}
\newacro{SDC}[SDC]{swampland distance conjecture}
\newacro{FRG}[FRG]{functional renormalization group}

\newcommand{\rmd}{{\rm d}}

\allowdisplaybreaks

\begin{document}

\title{(No) Swampland Distance Conjecture in Asymptotic Safety}
\author{Ivano Basile\,\orcidlink{0000-0001-6183-594X}\,}
\email[]{ivano.basile@to.infn.it}
\affiliation{INFN sezione di Torino, via Pietro Giuria 1, 10125 Torino, Italy}

\author{Benjamin Knorr\,\orcidlink{0000-0001-6700-6501}\,}
\email[]{knorr@thphys.uni-heidelberg.de}
\affiliation{Institut f\"ur Theoretische Physik, Universit\"at Heidelberg 12, 69120 Heidelberg, Germany}

\author{Alessia Platania\,\orcidlink{0000-0001-7789-344X}\,}
\email[]{alessia.platania@nbi.ku.dk}
\affiliation{Institute of Physics, University of Graz,
Universit\"atsplatz 5, 8010 Graz, Austria}
\affiliation{Center of Gravity, Niels Bohr Institute, Blegdamsvej 17, DK-2100 Copenhagen \O, Denmark}
\affiliation{Niels Bohr International Academy, Niels Bohr Institute, Blegdamsvej 17, DK-2100 Copenhagen \O, Denmark}

\author{Marc Schiffer\,\orcidlink{0000-0002-0778-4800}\,}
\email[]{marc.schiffer@ru.nl}
\affiliation{Institute for Mathematics, Astrophysics and Particle Physics, Radboud University, Heyendaalseweg 135, 6525 AJ Nijmegen, The Netherlands}

\begin{abstract}
The swampland distance conjecture posits that infinite-distance limits in the space of vacua or parameters are accompanied by towers of light species, driving the gravitational cutoff (the species scale) parametrically below the Planck scale. In this paper we show that the connection between infinite-distance limits and species limits does not hold in asymptotically safe quantum gravity. After discussing several settings in which the distinction is manifest, we focus on Einstein-Maxwell theory coupled to a massive charged fermion. We estimate the gravitational cutoff with the functional renormalization group, using the Wilson coefficient of the Goroff-Sagnotti term as a proxy. We find that the cutoff remains finite in Planck units as the gauge coupling is sent to zero. Infinite-distance limits are thus not species limits in this setup, reflecting the absence of UV/IR mixing in field-theoretic completions of gravity.
\end{abstract}
\maketitle

\section{Introduction}\label{sec:intro}

While the long-distance behavior of \ac{QG} is captured by \ac{EFT}, understanding its possible completions in the \ac{UV} is an outstanding problem, especially beyond perturbative limits. The swampland program \cite{Vafa:2005ui,Brennan:2017rbf,Palti:2019pca,vanBeest:2021lhn, Agmon:2022thq} aims at collecting the lessons of \ac{UV}-complete \ac{QG} and connecting them to the basic physical principles of quantum mechanics and gravity, often in terms of black-hole physics or more broadly holography. Swampland conjectures and principles have been extensively tested within string-theoretic setups. Nevertheless, it remains important to extend these ideas beyond~\cite{deAlwis:2019aud, Basile:2021krr, Knorr:2024yiu, Buoninfante:2024yth, Eichhorn:2024rkc, Basile:2025zjc}, both to refine the assumptions underlying swampland ideas and to test string universality, \textit{i.e.}, the idea that all consistent \ac{QG} theories have a stringy origin~\cite{Montero:2020icj, Bedroya:2021fbu}. In this work, we focus on the \ac{SDC} -- specifically on the interplay between infinite-distance and species limits -- and investigate its possible realization in the context of \ac{ASQG}, originally proposed by Weinberg in \cite{Weinberg:1980gg}, see~\cite{Percacci:2017fkn, Reuter:2019byg, Knorr:2022dsx, Eichhorn:2022gku, Morris:2022btf, Martini:2022sll, Wetterich:2022ncl, Platania:2023srt, Saueressig:2023irs, Pawlowski:2023gym, Bonanno:2024xne} for recent reviews. This is a field-theoretic approach to quantum gravity and matter, whose \ac{UV} completion is an \textit{interacting} fixed point of the renormalization group flow. When connecting swampland ideas with \ac{ASQG}, it is therefore essential to distinguish results that rest on perturbative arguments from those expected to apply to any consistent theory of \ac{QG}, including strongly coupled ones.

\paragraph*{Weakly coupled QG.} Within the last decade, considerable progress has been made in understanding the structure of \textit{weakly coupled} \ac{UV} completions of gravitational \ac{EFT}. Since gravitons couple to energy-momentum, the relevant notion of coupling in this context can be quantified by the expression $g_\text{grav}^2 \equiv \left( \Lambda_\text{QG} / M_\text{Pl} \right)^{d-2}$, where $M_\text{Pl}$ is the $d$-dimensional Planck scale and the \textit{gravitational cutoff} (sometimes also dubbed \textit{species scale}) $\Lambda_\text{QG}$ is the lowest energy scale above which no \ac{EFT} description exists~\cite{Dvali:2001gx, Veneziano:2001ah, Dvali:2007hz, Dvali:2007wp, Dvali:2009ks, Dvali:2010vm, Dvali:2012uq, Caron-Huot:2024lbf, ValeixoBento:2025bmv, Castellano:2022bvr, Castellano:2023aum, Castellano:2024bna, Calderon-Infante:2025ldq}.\footnote{In this paper we restrict to $d>3$, since this is the setting in which all swampland conditions are relevant.} Without loss of generality, in this paper we assume that the \ac{IR} theories of which we seek a \ac{UV} completion do not undergo any decompactification before reaching $\Lambda_\text{QG}$; otherwise, in the above definition of $g_\text{grav}$ one ought to replace $d$ with the maximal spacetime dimension in which an \ac{EFT} description exists. A \ac{UV} completion is then called weakly coupled if $g_\text{grav} \ll 1$. In this regime, it was possible to derive stringent constraints from the consistency of graviton scattering amplitudes, since the \ac{UV} completion must enter at tree level \cite{Cheung:2016wjt} via higher-derivative corrections or new (massive) weakly coupled species \cite{Bellazzini:2015cra}. Indeed, the analysis of \cite{Camanho:2014apa} shows that the spectrum must contain an infinite tower of such higher-spin species to preserve causality, and it was subsequently found that they arrange into infinitely many \cite{Eckner:2024pqt, Eckner:2025kve} asymptotically linear \cite{Caron-Huot:2016icg} Regge trajectories. The density of states of these species was also constrained by matching their thermodynamics with black holes at the threshold scale $\Lambda_\text{QG}$, as well as via scattering amplitudes \cite{Basile:2023blg, Basile:2024dqq, Bedroya:2024ubj, Herraez:2025clp}, singling out an exponential behavior (excluding Kaluza-Klein states signaling a decompactification). Similarly, in some supersymmetric settings, it is possible to recover some stringy characteristics from the bottom up by other means \cite{Kaufmann:2024gqo}. All in all, the spectrum of weakly coupled \ac{QG} exhibits many smoking guns of perturbative string theory. Likewise, the dynamics encoded in scattering amplitudes is also quite constrained by unitarity and causality \cite{Arkani-Hamed:2020blm, Geiser:2022exp, Bachu:2022gof, Albert:2024yap, Eckner:2024pqt, Calisto:2025tjo, Elvang:2026pmc}, especially beyond two-to-two processes \cite{Arkani-Hamed:2023jwn, Cheung:2025nhw, Basile:2026gnd}.\footnote{Adding additional \ac{UV} assumptions to the bootstrap can also fix some amplitudes uniquely \cite{Cheung:2024uhn, Cheung:2024obl, Cheung:2025tbr, Wan:2026pjq, Remmen:2026zmd}.}

\paragraph*{Strongly coupled QG.} Outside of weakly coupled \ac{UV} completions, a few results have been obtained via S-matrix bootstrap \cite{Guerrieri:2021ivu, Guerrieri:2022sod}, holography \cite{Harlow:2018tng, McNamara:2022xkg, Komatsu:2025cai} and other methods \cite{Kim:2019ths, Lee:2019skh, Kim:2019vuc, Montero:2020icj, Cvetic:2020kuw, Tarazi:2021duw, Bedroya:2021fbu, Hamada:2021bbz, Martucci:2022krl, McNamara:2022xkg, Bedroya:2023tch, Bedroya:2023xue, Bedroya:2023yci, Delgado:2024skw, Kim:2024eoa, Baykara:2025gcc, Lockhart:2026gvb}, but the situation is much less clear. In particular, outside of specific top-down settings such as M-theory, a natural question to pose is whether gravitational \ac{EFT} can be \ac{UV}-completed by a (strongly coupled) \ac{QFT}, \textit{i.e.}, \ac{ASQG} \cite{Percacci:2017fkn, Reuter:2019byg, Pawlowski:2020qer, Bonanno:2020bil, Knorr:2022dsx, Eichhorn:2022gku, Morris:2022btf, Martini:2022sll, Wetterich:2022ncl, Platania:2023srt, Saueressig:2023irs, Pawlowski:2023gym, Bonanno:2024xne, Laiho:2016nlp, Ambjorn:2024qoe, Ambjorn:2024bud, Loll:2019rdj, Ambjorn:2022naa}. This paper is part of a program that aims at comparing and identifying differences between \ac{ASQG} and stringy \ac{UV} completions. A substantial step in this direction was undertaken in~\cite{Basile:2025zjc}, where many arguments were revisited and refined, ultimately highlighting a basic conflict between a fundamental realization of \ac{ASQG} and black-hole microstates (and, relatedly, spacetime topology change). The situation has been made sharper even more recently \cite{McNamara:2026isz} in the context of the (axiomatic) gravitational path integral.

\paragraph*{Infinite-distance limits and \ac{ASQG}.} In this paper, we leverage the results discussed above to highlight a similar conflict in weakly coupled limits. In the context of the swampland program, such limits are in principle subsumed by the \ac{SDC} \cite{Ooguri:2006in}, which is usually framed as a statement on \textit{infinite-distance limits} in the space of vacua or field configurations.\footnote{The difference between the two is relevant in the presence of potentials \cite{Lust:2019zwm, Stout:2021ubb, Stout:2022phm, Basile:2022zee, Basile:2023rvm, Shiu:2023bay, Debusschere:2024rmi, Li:2023gtt, Palti:2024voy, Demulder:2024glx, Mohseni:2024njl, Palti:2025ydz, Demulder:2026cfo}.} According to the \ac{SDC}, in any infinite-distance limit, the cutoff drops much below the Planck scale, $\Lambda_\text{QG} \ll M_\text{Pl}$. Moreover, the converse can be argued to be true by applying methods and ideas from information theory \cite{Stout:2021ubb, Stout:2022phm} and holography \cite{Calderon-Infante:2023ler} to gravity, and is found to be the case in all known examples from string/M-theory; it has been shown in generality for perturbative string theory \cite{Aoufia:2024awo, Aoufia:2026bau} and holographic conformal field theory \cite{Baume:2023msm, Ooguri:2024ofs}. In this paper, we highlight, with a number of examples, that in \ac{ASQG} this equivalence does not hold and the \ac{SDC} is not satisfied. This further clarifies how \ac{ASQG} (and its effective counterpart) fits into the broader swampland program outlined in \cite{deAlwis:2019aud, Basile:2021krr, Eichhorn:2024rkc, Knorr:2024yiu}, complementing the (mostly) kinematic and topological considerations of \cite{Basile:2025zjc} with a dynamical perspective.

Some of the examples we discuss do not pertain to spaces of vacua or field configurations (say, moduli spaces); rather, they involve limits in spaces of free parameters, which in holographic \ac{QG} are believed to be absent \cite{Cecotti:2018ufg, McNamara:2020uza, Komatsu:2025cai}. The fact that these are allowed (at least in principle) is another manifestation of our main point: the stark differences between the \ac{ASQG} scenario and, 
\textit{e.g.}, string/M-theory trace back to the underlying physical principles, rather than to the technical details or computational frameworks. This theme, introduced in \cite{Basile:2025zjc}, echoes in infinite-distance limits of \ac{ASQG}. As we shall discuss, the \ac{UV}/\ac{IR} connection between the species scale and infinite-distance limits, familiar in the swampland context, is absent. Although our main example involves limits in the space of parameters (namely, gauge couplings), we will also discuss examples that are more conventional in the swampland literature. Moreover, the main example of gauge couplings can be modified by including a neutral scalar field and studying the gauge couplings as functions of their expectation values.

\section{Infinite-distance vs. species limits}\label{sec:distance}

In this work we investigate the distinction between infinite-distance limits and species limits in \ac{ASQG}. As we have explained, in a species limit $\Lambda_\text{QG}/M_\text{Pl} \to 0$, or equivalently $g_\text{grav} \to 0$, which (at least in the absence of any decompactifying extra dimensions) was argued to require the presence of infinite towers of higher-spin species gapped at $\Lambda_\text{QG}$. If this scenario leads to a weakly coupled fundamental string, species limits are infinite-distance limits,\footnote{Analogously, decompactifications are infinite-distance limits where radions go to infinity in field space.} since $\Lambda_\text{QG}/M_\text{Pl} \to 0$ translates into a dilaton $\phi \to -\infty$. A natural question is then whether infinite-distance limits are necessarily species limits, where towers of massive species above the \ac{EFT} cutoff become light in Planck units.\footnote{The full content of the \ac{SDC} includes that the tower mass gap in Planck units vanishes \textit{exponentially} in the proper diverging distance \cite{Ooguri:2006in}. This part of the conjecture seems to be specifically related to having Einstein gravity in the \ac{IR} \cite{Stout:2022phm, Basile:2022sda, vandeHeisteeg:2023ubh, Calderon-Infante:2023ler}.} More pertinently to \ac{ASQG}, according to the above considerations (see also \cite{Basile:2025zjc}), species limits are inconsistent with a field-theoretic \ac{UV} completion of gravity. Hence, we study settings in which infinite-distance limits seem to be possible, and ask whether they lead to species limits. Before moving on to the main example of the paper (point \textit{d}), let us briefly discuss three known examples (points \textit{a}, \textit{b}, and \textit{c}) where this issue is relevant.

\paragraph{Small-volume limits.} Upon compactification of a gravitational theory, say on a circle, the naive field space of the dimensionally reduced \ac{EFT} includes the region where the proper radius of the extra dimension(s) vanishes. When these limits are not obstructed by corrections \cite{Klaewer:2020lfg, Alvarez-Garcia:2021pxo, FierroCota:2023bsp, Cvetic:2025nfx, Kaufmann:2026fli, Kaufmann:2026mha, Kaufmann:2026tsy}, the \ac{SDC} implies the presence of a light tower of species which resembles winding modes of extended objects. This was used in \cite{Kim:2019ths, Lee:2019skh, Kim:2019vuc, Tarazi:2021duw, Martucci:2022krl, Kim:2024eoa, Baykara:2025gcc} to rule out infinitely many \acp{EFT}. In such limits, the \ac{SDC} is clearly violated by \ac{ASQG}, since there are no light towers available. As also mentioned in \cite{Basile:2025zjc}, this conclusion can be avoided if strong-coupling effects obstruct these limits. Moreover, in this context small-volume limits (whenever available) are not species limits, since the effective gravitational coupling $g_\text{grav}$ does not vanish. Indeed, the higher-derivative corrections to the lower-dimensional \ac{EFT} are weighted either by the higher-dimensional Planck scale or by the Kaluza-Klein scale, neither of which vanishes in Planck units for small volumes. However, the \ac{EFT} may still break down in the ordinary way, \textit{i.e.}, if the typical energy scale of the extra dimensions becomes large.

\paragraph{Shift-symmetric scalar.} The same computational schemes (most prominently, the \ac{FRG}) used to investigate the scenario of \ac{ASQG} provided evidence that \ac{ASQG} is compatible with exact global symmetries, see~\cite{Eichhorn:2022gku, Eichhorn:2026uqj} for an overview of explicit examples. An intuitive rationale for this is that symmetries can be preserved by the \ac{RG} flow, insofar as the theory space containing it also preserves the symmetry.\footnote{In practice, this involves having a symmetry-preserving regulator.} A simple example is a real scalar field $\phi$ which is symmetric under shifts $\phi \mapsto \phi + \text{constant}$, see \cite{Narain:2009fy,Percacci:2015wwa, Eichhorn:2017eht, Eichhorn:2017als, Laporte:2021kyp} for examples where a scalar potential is not generated in \ac{ASQG}. This implies that $\phi$ only has derivative couplings in the effective action. Especially when part of the shift symmetry is gauged, say $\phi \sim \phi + C$ is declared to be periodic with period $C$, such a field may be dubbed an axion. However, in both top-down and phenomenological models of the axion, the remaining continuous shift symmetry is broken by instanton effects. By contrast, here we have in mind an \textit{exactly} shift-symmetric field, whose low-energy effective Lagrangian
\begin{equation}\label{eq:shift_symmetric_lagrangian}
    \mathcal{L}_\text{eff} = (\partial \phi)^2 + \dots
\end{equation}
is only corrected by derivative couplings, even in the presence of gravity. In any \ac{EFT} with scalar fields $\{\varphi^i\}$, the kinetic terms $G_{ij}(\varphi) \, \partial \varphi^i \cdot \partial\varphi^j$ define a Riemannian metric on the manifold $\mathcal{M}_\text{scalar}$ of field values. For a shift-symmetric real scalar field (with no partial gauging), Eq.~\eqref{eq:shift_symmetric_lagrangian} implies that $\mathcal{M}_\text{scalar} = \mathbb{R}$ equipped with the standard Euclidean metric; in particular, $\phi \to \pm \infty$ lies at infinite distance. Here we plainly see the violation of the \ac{SDC}: by definition, higher-derivative Wilson coefficients -- including those encoding the gravitational cutoff $\Lambda_\text{QG}$ --  cannot depend on $\phi$, and thus in this setting infinite-distance limits are not species limits. Relatedly, in this example there is an exact global symmetry by definition.

\paragraph{Asymptotically safe theories with many vector fields.} In the presence of $N$ light species of quantum fields, the gravitational cutoff in $d>2$ dimensions is parametrically bounded by~\cite{Dvali:2001gx, Veneziano:2001ah, Dvali:2007hz, Dvali:2007wp, ValeixoBento:2025bmv}
\begin{equation}\label{eq:species_bound}
    \Lambda_\text{QG} \lesssim \frac{M_\text{Pl}}{N^{\frac{1}{d-2}}} \, ,
\end{equation}
also called the \textit{species bound}. Investigating \ac{ASQG} for $N\gg 1$ indicates that some large-$N$ limits are obstructed by the existence of the \ac{UV} fixed point; in other words, there is evidence that a suitable fixed point might cease to exist if there is too much matter of specific kinds \cite{Dona:2013qba, Meibohm:2015twa}. However, it seems that the allowed number of vector fields is unbounded, indeed lowering the gravitational cutoff according to Eq.~\eqref{eq:species_bound}.\footnote{From an \ac{RG} flow perspective, the cutoff is encoded by the onset of non-perturbative scaling of the \ac{RG} trajectory.} Whether this species limit constitutes an infinite-distance limit is more subtle, since the number of vectors is a discrete quantity. As mentioned in the introduction, there are a number of approaches to address this issue \cite{Lust:2019zwm, Stout:2021ubb, Stout:2022phm, Basile:2022zee, Basile:2023rvm, Shiu:2023bay, Debusschere:2024rmi, Li:2023gtt, Palti:2024voy, Demulder:2024glx, Mohseni:2024njl, Palti:2025ydz, Demulder:2026cfo}. Whether large-$N$ limits of ASQG are consistent with asymptotic causality~\cite{Camanho:2014apa, Cheung:2016wjt}, or are cut off by strong-coupling effects or the disappearance of the fixed point, requires addressing the arguments of \cite{Cheung:2016wjt} to the effect that weakly coupled \ac{UV}-completions of gravity occur at tree level.

\paragraph{Vanishing electrodynamic coupling.} In Einstein-Maxwell theory coupled to massive charged matter (which one may term \textit{Einstein-QED}), the \ac{IR} value of the gauge coupling $e_\text{IR}$ is a non-negative parameter. As discussed at length in \cite{Stout:2021ubb, Stout:2022phm} (and references therein), a natural and physically meaningful Riemannian metric on the space of parameters is given by the (quantum) information metric, whose line element $\rmd s^2$ was computed to be \cite{Stout:2022phm}
\begin{equation}\label{eq:gauge_coupling_metric}
    \rmd s^2 = \frac{\rmd e_\text{IR}^2}{e_\text{IR}^2} \, ,
\end{equation}
consistently with the exact Zamolodchikov metric of $\mathcal{N}=2$ superconformal gauge theories \cite{Baume:2020dqd, Perlmutter:2020buo}. Thus, $e_\text{IR} \to 0^+$ lies at infinite distance, at least when gravity is not taken into account. The above expression for the asymptotic metric as $e_\text{IR}\to 0^+$ is corrected by the presence of matter; since the theory is \ac{IR}-free, the leading correction is given by the form factor induced by the vacuum polarization $\Pi(k^2)$ (upon integrating out the charged fermion of mass $m$), or equivalently by the running coupling $e_k(e_\text{IR})$, where the \ac{IR} coupling $e_\text{IR} = e_{k=0}(e_\text{IR})$ is kept fixed. As $e_{\text{IR}} \to 0^+$ the dominant correction arises at one-loop level, so that $e_k^2(e_\text{IR}) \sim e_\text{IR}^2/(1 - \frac{e_\text{IR}^2}{2\pi^2}\Pi(k^2))$, where we defined
\begin{equation}\label{eq:vacuum_polarization}
    \Pi(k^2) \equiv \int_0^1 \rmd x \, x(1-x) \log\left(1+x(1-x)\frac{k^2}{m^2}\right) .
\end{equation}
The metric can be computed using the methods of \cite{Stout:2021ubb,Stout:2022phm}. At one-loop level, it is modified according to
\begin{align}\label{eq:gauge_coupling_metric_correction}
    & -\rmd e_\text{IR}^2 \int \frac{\rmd^3k}{(2\pi)^3} \partial_{e_\text{IR}}\partial_{e_\text{IR}'}\log\frac{e_k(e_\text{IR})^2+e_k(e_\text{IR}')^2}{e_k(e_\text{IR})^2 e_k(e_\text{IR}')^2}\Bigg|_{e_\text{IR}'=e_\text{IR}} \nonumber \\ 
    & = \frac{\rmd e_\text{IR}^2}{e_\text{IR}^2} \int \frac{\rmd^3k}{(2\pi)^3} \frac{1}{(1-\frac{e^2_\text{IR}}{2\pi^2}\Pi(k^2))^2} \, .
\end{align}
As in \cite{Stout:2022phm}, the spatial volume and the loop integrals are cut off at scales $L_\text{IR}$ and $\Lambda_\text{UV}$ (below the one-loop Landau pole) and the intensive metric is extracted by dividing by $(L_\text{IR}\Lambda_\text{UV})^3$. The upshot of this calculation is that, since $\Pi(k^2) > 0$, the resulting distance to $e_{\text{IR}} = 0$ remains infinite even including the one-loop correction.

We do not expect the effects of gravity to qualitatively affect the small-coupling information geometry of parameter space. This is because the one-loop QED contribution makes the divergence in the distance worse, and this effect cannot be overcome by gravity insofar as the charged fermion is (parametrically) lighter than the Planck scale. Thus one can ask whether, and how, the gravitational cutoff $\Lambda_\text{QG}$ of such \acp{EFT} scales as $e$ is taken to zero. In particular, in $d=4$ where $e$ is dimensionless, one can write $\Lambda_\text{QG} = M_\text{Pl} f(e)$, and ask whether $f(e)$ diverges as $e \to 0^+$. In the following section, we will investigate this question by estimating $\Lambda_\text{QG}$ via the \ac{FRG}, employing a truncation which includes the Goroff-Sagnotti coupling~\cite{Goroff:1985sz, Goroff:1985th} as a proxy for $\Lambda_\text{QG}$. This is particularly convenient since in $d=4$ it is the first gravitational term that contributes to (perturbative) graviton scattering. As we shall see, it turns out that $f(e)$ does not diverge as $e \to 0^+$, consistently with the fact that \ac{ASQG} cannot admit species limits, even if $e \to 0^+$ is an infinite-distance limit. This also shows that \ac{ASQG} does not obey the magnetic weak gravity conjecture \cite{Arkani-Hamed:2006emk, Harlow:2022ich}, which is consistent with the fact that there is no obstruction to restoring a global symmetry.\footnote{Relatedly, in light of recent derivations of the weak gravity conjecture from the gravitational path integral~\cite{DiUbaldo:2026lcl, Herderschee:2026mwz}, this violation is also consistent with the absence of topology change in \ac{ASQG}~\cite{Basile:2025zjc}. In asymptotically anti-de Sitter spacetime, the same holds for holographic arguments \cite{Aharony:2021mpc, Popov:2026ofo, Orlando:2026jzp}.}. Whether the electric weak gravity conjecture in this example is obeyed instead depends on the charge-to-mass ratio of the matter content of the theory; in particular, a sufficiently light unit-charge fermion would satisfy the electric weak gravity conjecture in its original form, but not its refinements involving towers of single-particle states. Before proceeding, we emphasize that we are not interested in the dependence of the gravitational cutoff on the gauge coupling along the \ac{RG} flow -- indeed, the region with zero gauge coupling is preserved by the flow. Rather, we will first compute the landscape of allowed \ac{IR} values of the gauge coupling, and consider the limit of vanishing gauge coupling within this space.

\section{Asymptotically safe Einstein-QED}\label{sec:AS}

We now turn to the main example of this paper: an Abelian gauge field minimally coupled to a massive Dirac fermion and to gravity, which we refer to as Einstein-QED. Our aim is to determine whether the gravitational cutoff $\Lambda_\text{QG}$ is driven below the Planck scale as the \ac{IR} gauge coupling is sent to zero, \textit{i.e.}, whether the infinite-distance limit discussed in Sec.~\ref{sec:distance} is also a species limit. To this end, we embed the theory in \ac{ASQG} and compute its \ac{RG} flow with the \ac{FRG}, using the Wilson coefficient of the Goroff-Sagnotti term $C^3$ as a proxy for $\Lambda_\text{QG}$. In this section, we briefly review the \ac{FRG} and the status of Abelian gauge couplings in \ac{ASQG}, and present our results in Sec.~\ref{sec:results}. 

\subsection{Functional RG setup}

\ac{ASQG} is a non-perturbatively renormalizable \ac{QFT}, characterized by an interacting \ac{RG} fixed point at high energies. To study infinite distances and species limits in \ac{ASQG}, we need to determine how gravitational and gauge couplings are related in the \ac{IR}. To this end, we shall use the ideas developed in~\cite{Basile:2021krr, Knorr:2024yiu} to extract the set of Wilson coefficients stemming from an asymptotically safe \ac{UV} completion. At the technical level, we employ the \ac{FRG}, which implements the Wilsonian idea of integrating out quantum fluctuations according to their momentum shell. The \ac{FRG} is based on the scale-dependent effective action $\Gamma_k$, which includes quantum fluctuations with momenta $p^2\lesssim k^2$, where $k$ is the \ac{RG} scale. As such, $\Gamma_k$ interpolates between the classical action at $k\to\infty$,\footnote{This is up to the reconstruction problem \cite{Manrique:2009tj,Morris:2015oca,Fraaije:2022uhg}.} where no quantum fluctuations are integrated out, and the full quantum 1PI effective action at $k\to0$ where all quantum fluctuations are integrated out: this is the physical limit at which Wilson coefficients can be extracted. The \ac{FRG} provides a differential equation~\cite{Wetterich:1992yh, Morris:1993qb, Ellwanger:1993mw, Reuter:1996cp} for $\Gamma_k$, which encodes the change of the system when changing the \ac{RG} scale $k$, \textit{i.e.}, when integrating out more modes. The resulting flow equation is given by
\begin{equation}
k \partial_k \,\Gamma_k=\frac{1}{2}\mathrm{STr}\left(\left(\Gamma_k^{(2)}+\mathcal{R}_k\right)^{-1} \, k\partial_k \mathcal{R}_k\right)\,,
\end{equation}
where $\Gamma_k^{(2)}$ denotes the second functional derivative of $\Gamma_k$ with respect to all fields, and where $\mathcal{R}_k$ is the regulator, which implements the shell-by-shell integration of quantum fluctuations by providing a momentum-dependent mass term to the fields. Since $\Gamma_k$ at any finite $k$ depends on the (unphysical) regulator $\mathcal{R}_k$, physical results need to be read off at $k\to0$. For a review of the \ac{FRG}, see~\cite{Dupuis:2020fhh}.

$\Gamma_k$ in principle includes all operators that are compatible with the symmetries of the system. For practical computations, however, one approximates $\Gamma_k$, and hence the dynamics of the system, by a (typically finite) subset of operators. In this work, we focus on quantum gravity coupled to a simple matter model. Therefore, we split $\Gamma_k$ according to
\begin{equation}
    \Gamma_k= \Gamma^{\mathrm{grav}}_k + \Gamma^{\mathrm{mat}}_k\,,
\end{equation}
where $\Gamma^{\mathrm{grav}}_k$ consists of the Einstein-Hilbert action plus the Goroff-Sagnotti term
\begin{align}
    \Gamma^{\mathrm{grav}}_k= \frac{1}{16\pi G_{N,k}} &\int \rmd^4x \, \sqrt{g} \,  \big\{ 2\Lambda_k - R \notag \\
    &+ G_{C^3,k} C_{\mu\nu}^{\phantom{\mu\nu}\rho\sigma} C_{\rho\sigma}^{\phantom{\rho\sigma}\tau\omega} C_{\tau\omega}^{\phantom{\tau\omega}\mu\nu} \big\} \, ,
\end{align}
where we have introduced the scale-dependent Newton coupling $G_{N,k}$, cosmological constant $\Lambda_k$ and Weyl-cubed coupling $G_{C^3,k}$. Complementing this, we approximate the dynamics of the matter sector by
\begin{equation}
    \Gamma^{\mathrm{mat}}_k= \!\! \int \rmd^4x \sqrt{g} \left[ \frac{1}{4e_k^2} F_{\mu\nu} F^{\mu\nu} \!+ \mathbf{i} Z_{\Psi,k} \bar\Psi \left(\slashed{D} +M_{\Psi,k} \right) \Psi \right] ,
\end{equation}
which is the classical action of QED and contains the Abelian charge $e_k$ and the fermion mass $M_{\Psi,k}$ as couplings. The covariant derivative contained in $\slashed{D}$ is covariant with respect to the $U(1)$ group and gravity. Additionally, $\Gamma_k$ is supplemented with appropriate gauge-fixing terms and resulting Faddeev-Popov ghosts for the graviton sector. Furthermore, we employ a non-linear parameterization of metric fluctuations, which ensures that the cosmological constant is removed from the graviton propagator and hence decouples from the other couplings. We provide more technical details on the setup in App.~\ref{app:setup}. 

We introduce dimensionless quantities
\begin{equation}
\begin{aligned}
    g = & G_{N,k} k^2 \, , \quad \lambda = \Lambda_k k^{-2} \, , \\
    g_{C^3} = & G_{C^3,k} k^4 \, , 
   \quad m_\Psi^2 = M_{\Psi,k}^2 k^{-2} \, ,
\end{aligned}
\end{equation}
where we drop the subscript $k$ for the dimensionless couplings to ease the notation. 

\subsection{The \texorpdfstring{$U(1)$}{U(1)} sector in ASQG}
In this work, we focus on an Abelian gauge field coupled to \ac{ASQG}. To set the stage, we briefly review the status of the Abelian gauge coupling in the context of \ac{ASQG}. The Abelian sector features the coupling $e$, the Abelian charge.\footnote{Here we will, for simplicity, talk about a charge. In the Standard Model, this would be the Abelian hypercharge $g_{\mathrm{Y}}$ rather than the electromagnetic charge $e$. For the purpose of the present discussion, this difference is not important, however.} The scale dependence of $e$ is schematically given by
\begin{equation}
k\partial_k e= -f_g\, e + \#_{\mathrm{matter}}\, e^3 + \mathcal{O}(e^5)\,,
\end{equation}
where $\#_{\mathrm{matter}}$ is the universal one-loop contribution from matter fluctuations, and where $f_g$ parameterizes leading-order gravitational contributions, which can be finite above the Planck scale, and is approximately zero below. The pure matter system, \textit{i.e.}, for $f_g=0$, features a Landau pole, where the scale-dependent coupling $e(k)$ diverges at finite $k$. This is the consequence of the free fixed point $e_\ast=0$ being an irrelevant, \textit{i.e.}, \ac{IR}-attractive direction. We see that, if $f_g>0$, gravitational fluctuations counteract matter fluctuations. Furthermore, for small enough $e$, they dominate, and hence turn the free fixed point into an \ac{IR}-repulsive direction. Therefore, if $f_g>0$ holds in \ac{ASQG}, the gauge coupling becomes asymptotically free. 

Within the \ac{FRG}, it was found that $f_g\geq0$ \cite{Daum:2009dn, Harst:2011zx, Folkerts:2011jz, Christiansen:2017gtg, Eichhorn:2017lry, Christiansen:2017cxa, Riabokon:2025ozw} in several approximations and setups.\footnote{An apparent discrepancy with perturbative results \cite{Robinson:2005fj, Pietrykowski:2006xy, Toms:2007sk, Ebert:2007gf, Tang:2008ah, Toms:2008dq, Toms:2009vd, Ellis:2010rw, Anber:2010uj, Toms:2010vy}, specifically those employing dimensional regularization, was resolved in \cite{deBrito:2022vbr}.} On the one hand, this provides a UV-completion of the $U(1)$ coupling by making it asymptotically free. On the other hand, the gravitational contribution $f_g$ gives rise to an additional, interacting fixed point $e_\ast>0$. At this fixed point, the gauge coupling is an \ac{IR}-attractive direction, such that the resulting \ac{IR} value of $e$ is a prediction from the underlying \ac{UV} completion~\cite{Eichhorn:2017lry}. The unique trajectory emanating from $e_\ast>0$ also acts as an upper bound for any \ac{UV}-complete trajectory. Hence, the \ac{IR} value resulting from $e_\ast>0$ limits the landscape of all possible values of $e$ that can be \ac{UV}-completed within \ac{ASQG}. 

\section{Infinite distances vs. species limits in ASQG}\label{sec:results}

We now discuss our computations and findings. For the considered set of beta functions, which we report in App.~\ref{app:setup}, we find several fixed points. Most of these are either at very strong coupling, and thus not reliable, or they do not connect to the correct \ac{IR} physics. Filtering these out, we find two interesting fixed points, which differ in the behavior of the Abelian gauge coupling. At fixed point 1 (FP1), the Abelian gauge coupling is asymptotically free and relevant, whereas at fixed point 2 (FP2), the Abelian gauge coupling is asymptotically safe and irrelevant. This picture is in agreement with previous computations~\cite{Daum:2009dn, Harst:2011zx, Folkerts:2011jz, Christiansen:2017gtg, Eichhorn:2017lry, Christiansen:2017cxa, Riabokon:2025ozw}. The fixed-point values of all couplings and the critical exponents are summarized in Tab.~\ref{tab:FPs}.

\begin{table}
    \centering
    \begin{tabular}{c|c|c}
        & FP1 & FP2 \\ \hline \hline
        $g_\ast$ & $1.725$ & $1.742$ \\
        $\lambda_\ast$ & $0.1022$ & $0.0991$ \\
        $g_{C^3\ast}$ & $-1.570 \times 10^{-5}$ & $-1.509 \times 10^{-5}$ \\
        $e_\ast^2$ & $0$ & $24.23$ \\
        $m_{\Psi\ast}^2$ & $0$ & $0$ \\ \hline
        $\theta_1$ & $4$ & $4$ \\
        $\theta_2$ & $2.398$ & $3.257$ \\
        $\theta_3$ & $1.759$ & $2.416$ \\
        $\theta_4$ & $0.3182$ & $-0.3126$ \\
        $\theta_5$ & $-20.67$ & $-20.85$ \\ \hline\hline
    \end{tabular}
    \caption{\label{tab:FPs}Overview of fixed-point values and critical exponents for the two interesting fixed points FP1 and FP2.}
\end{table}

For both fixed points, the fermion mass is zero and corresponds to a relevant parameter, allowing us to tune the physical mass to any value we desire. The $C^3$-coupling is numerically close to zero and highly irrelevant; thus, its physical value is a prediction~\cite{DelPorro:2025fiu}. Both Newton's constant and the cosmological constant are relevant; the latter has an exact critical exponent of $4$ due to our specific setup. 

The landscapes of these two fixed points -- \textit{i.e.}, the sets of \acp{EFT} obtained in the $k\to0$ limit of \ac{RG} trajectories departing from these fixed points in the \ac{UV} --  are connected. Starting from FP1 and at a fixed \ac{IR} fermion mass, we can tune the \ac{IR} value of the Abelian gauge coupling up to the value predicted by FP2. The landscape of FP2 is thus part of the boundary of the landscape of FP1. The full landscape will be discussed elsewhere.

Let us now focus on the part that is relevant for the infinite-distance limit in our system. This corresponds to tuning the Abelian gauge coupling to zero while keeping the fermion mass fixed. In this limit, we investigate what happens to the Wilson coefficient of the $C^3$-coupling. As has been realized before~\cite{Codello:2010mj, Basile:2021krr, Knorr:2024yiu, Knorr:2026vax}, the limit $k\to0$ in the derivative expansion is subtle in the \ac{FRG}, in particular in gravity. Consequently, we have to subtract logarithmic pieces~\cite{Basile:2021krr,Knorr:2024yiu,DelPorro:2025fiu,DelPorro:2025wts} to cleanly define the Wilson coefficient for $g_{C^3}$. In particular,
\begin{equation}
    w_{C^3} := \lim_{k\to0} \left[ \frac{g_{C^3}}{(G_N k^2)^2} - \frac{23}{60480\pi^2} \ln (G_N k^2) \right] \, ,
\end{equation}
where $w_{C^3}$ is the dimensionless Wilson coefficient, corresponding to the physical $C^3$-coupling in Planck units. This subtraction is due to the difference between the Wilsonian and quantum effective actions originating from integrating over fluctuations of massless modes. In the context of the gravitational cutoff, or species scale, this was discussed recently in \cite{vandeHeisteeg:2023dlw}. In the case at hand, the specific choice of subtraction point for the logarithmic term is immaterial, since we are only interested in the dependence on the gauge coupling.

\begin{figure}[t!]
\centering
\includegraphics[width=\linewidth]{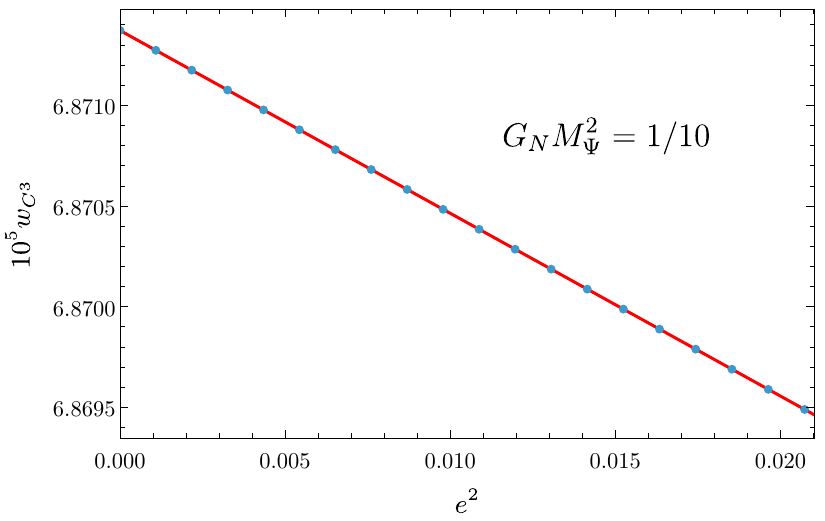} 
\caption{\label{fig:WCmsq01}Wilson coefficient of the $C^3$-coupling for fixed fermion mass $G_N M_\Psi^2=1/10$ as a function of the Abelian gauge coupling. The blue dots indicate our computations, the red line is a linear fit. No divergences are found in the limit $e^2\to0$.}
\end{figure}

We thus compute $w_{C^3}$ at fixed fermion mass in the limit $e\to0$. The result is shown in Fig.~\ref{fig:WCmsq01} for $G_N M_\Psi^2=1/10$. We find that the limit $e\to0$ is smooth and agrees with the data point computed for $e=0$ directly. The qualitative picture remains the same when the fermion mass is lowered to phenomenologically relevant values. Thus, we find no indication of a divergence of the Wilson coefficient in this limit within \ac{ASQG}.

\section{Conclusions}\label{sec:conclusion}

In this paper we have explored the interplay between \ac{ASQG} and the \ac{SDC}, applying the broad conceptual picture of \cite{Basile:2025zjc} to specific settings. We discussed a few examples, namely compactifications, shift-symmetric scalars, models with many species, and the gauge coupling in QED. The first two involve limits in field space, which are more familiar in the swampland literature (because string theory has no free parameters). Our main example, QED coupled to gravity, is a suitable testbed for many ideas in this context, most prominently the weak gravity conjecture and completeness of charges~\cite{Polchinski:2003bq, Banks:2010zn, Harlow:2018tng}. Here we computed (a proxy for) $\Lambda_\text{QG}$ as a function of the IR gauge coupling within the simplest FRG truncation. We found that $\Lambda_\text{QG}$ does not vanish (in Planck units) as the \ac{IR} gauge coupling is sent to zero.

If one interprets or extends the \ac{SDC} as a statement about free parameters and the natural geometry of parameter space, this violation of the \ac{SDC} is a manifestation that there are no species limits in \ac{ASQG}: by definition, the \ac{UV} completion is field-theoretic, and no towers of additional degrees of freedom can enter (except possibly for Kaluza-Klein states in compactifications). Another aspect that we have emphasized is that the gauge coupling in this setting is a free parameter, while in holographic \ac{QG} none are expected. Still, as in the other examples discussed in Sec.~\ref{sec:distance}, the \ac{SDC} is violated: infinite-distance limits are not species limits. From the perspective of \ac{ASQG} this distinction is not surprising, since in \ac{QFT} there is no such relation \textit{a priori} between these two notions. From the perspective of the swampland, the origin of this ultimately lies in the fact that the \ac{SDC} is a statement about \ac{UV}/\ac{IR} mixing, and thus should not be expected to hold if one does not expect such phenomena in the first place. It is in principle straightforward to modify the QED example by including a scalar field so that the gauge coupling becomes field-dependent.

These considerations tie into the leitmotif presented in \cite{Basile:2025zjc}. In this sense, it is fruitful to focus on the essential structural reasons why \ac{ASQG} seems to violate many swampland conditions, \textit{e.g.}, by having global symmetries and infinite-distance limits. These structural reasons are related to black-hole physics and holography, and keeping them in mind clarifies the overall picture of how \ac{ASQG} fits within the swampland program, and what questions should be asked to further probe this direction. In other words, navigating the swampland is simpler with the right boots. 

\begin{acknowledgments}
The research of A.P. is supported by a research grant (VIL60819) from VILLUM FONDEN. The Center of Gravity is a Center of Excellence funded by the Danish National Research Foundation under grant No. 184. This project has received funding from the European Union's Horizon 2020 research and innovation programme under the Marie Sk\l{}odowska-Curie grant agreement No 101299389 and No 101131233. This work is supported by Simons Foundation International \cite{sfi} and the Simons Foundation \cite{sf} through Simons Foundation grant SFI-MPS-BH-00012593-11. The research of M.S. is supported by an NWO Veni grant under grant ID  [\url{https://doi.org/10.61686/SUPEH07195}].

Claude Opus 5.5 was used to improve the clarity, consistency, and language of the manuscript. Access to Claude was provided through the Claude Team for Scientists program of Anthropic. The authors take full responsibility for the content of the paper.
\end{acknowledgments}


\appendix

\begin{widetext}

\section{Setup and beta functions}
\label{app:setup}

In this appendix, we briefly present the setup we used to derive the beta functions analyzed in this work. We base our discussion on the effective average action
\begin{equation}
    \Gamma_k = \int \rmd^4x \, \sqrt{g} \, \left[ \frac{1}{16\pi G_{N,k}} \left\{ 2\Lambda_k - R + G_{C^3,k} C_{\mu\nu}^{\phantom{\mu\nu}\rho\sigma} C_{\rho\sigma}^{\phantom{\rho\sigma}\tau\omega} C_{\tau\omega}^{\phantom{\tau\omega}\mu\nu} \right\} + \frac{1}{4e_k^2} F_{\mu\nu} F^{\mu\nu} + \mathbf{i} \, Z_{\Psi,k} \, \bar\Psi ( \slashed{D} + M_{\Psi,k} ) \Psi \right] \, .
\end{equation}
Our running couplings are thus the gravitational constant $G_{N,k}$, the cosmological constant $\Lambda_k$, the Goroff-Sagnotti coupling $G_{C^3,k}$, the electric charge $e_k$, the fermion wave function $Z_{\Psi,k}$, and the fermion mass term $M_{\Psi,k}$. We introduce dimensionless quantities
\begin{equation}
    g = G_{N,k} k^2 \, , \quad \lambda = \Lambda_k k^{-2} \, , \quad g_{C^3} = G_{C^3,k} k^4 \, , \quad m_\Psi^2 = M_{\Psi,k}^2 k^{-2} \, ,
\end{equation}
where we drop the subscript $k$ for the dimensionless couplings to ease the notation. We then define beta functions and anomalous dimensions via
\begin{equation}
    \beta_g = k \partial_k g \, , \quad \beta_\lambda = k \partial_k\lambda \, , \quad \beta_{g_{C^3}} = k\partial_k g_{C^3} \, , \quad \eta_a = -e^2 k \partial_k \frac{1}{e^2} \, , \quad \eta_\Psi = -k \partial_k \ln Z_{\Psi,k} \, , \quad \beta_{m_\Psi^2} = k \partial_k m_\Psi^2 \, .
\end{equation}
To extract them, for the gravitational beta functions $\beta_g, \beta_\lambda, \beta_{g_{C^3}}$, we use the background field approximation, similar to~\cite{Gies:2016con, Baldazzi:2023pep}. For the anomalous dimensions and the mass, we compute the flow of the photon and fermion propagator.

In terms of technical choices, we employ a harmonic gauge condition for gravitational fluctuations, and parameterize metric fluctuations via an ``on-shell'' parameterization~\cite{Falls:2015qga},
\begin{equation}
    g_{\mu\nu} = \bar g_{\mu\nu} + h_{\mu\nu} + \frac{1}{2} \left( \frac{d-4}{d-2} h_{\mu\alpha} h^\alpha_{\phantom{\alpha}\nu} + \frac{2}{d(d-2)} \bar g_{\mu\nu} h_{\alpha\beta} h^{\alpha\beta} - \frac{d-4}{d-2} h_{\mu\nu} h^\alpha_{\phantom{\alpha}\alpha} + \frac{d-6}{2d(d-2)} \bar g_{\mu\nu} h^\alpha_{\phantom{\alpha}\alpha} h^\beta_{\phantom{\beta}\beta} \right) \, ,
\end{equation}
where $d$ is the dimension. This parameterization has the advantage that the graviton two-point function is the same off-shell and on-shell. At a technical level, it removes the cosmological constant from the two-point function. A factor of $1/\sqrt{G_{N,k}}$ is included in the gauge-fixing condition, and thus propagates into the ghost sector as well. For the photon, we choose Landau gauge. We choose a type-II regulator~\cite{Codello:2008vh} in all sectors, with the endomorphism that arises from the above action, and a linear shape function~\cite{Litim:2001up}.

This setup results in the following equations:
\begin{subequations}
\begin{align}
    \frac{\beta_\lambda + (2-\eta_N)\lambda}{8\pi g} &= \frac{1}{2} \frac{1}{16\pi^2} \left[ \left( 2-\eta_N \right) + \left( 2 - \frac{\eta_a}{2} \right) - \frac{4N_f}{1+m_\Psi^2} \left( 1 - \frac{\eta_\Psi}{6} \right) \right] \, , \\
    \frac{\eta_N}{16\pi g} &= \frac{1}{2} \frac{1}{16\pi^2} \left[ \left(-\frac{32-3\eta_N}{6}\right) + \left( -\frac{4}{3} + \frac{\eta_a}{4} \right) + \frac{N_f}{3(1+m_\Psi^2)} \left(2 - \frac{\eta_\Psi}{2} \right) \right] \, , \\
    \frac{\beta_{g_{C^3}} - (4+\eta_N)g_{C^3}}{16\pi g} &= \frac{1}{2} \frac{1}{16\pi^2} \bigg[ \bigg( -\frac{\eta_N}{2520} + \frac{17}{2} g_{C^3} \left( 6 - \eta_N \right) - \frac{7}{40} g_{C^3}^2 \left( 21 + 2 \eta_N \right) + \frac{3}{64} g_{C^3}^3 \left( 18 - \eta_N \right) \bigg) \nonumber \\
    &\quad - \frac{\eta_a}{5040} + \frac{N_f \eta_\Psi}{3780(1+m_\Psi^2)} \bigg] \, , \\
    \eta_a &= N_f \,e^2\,\left[\frac{(\eta_{\Psi}-2)}{24\pi^2(1+m_\Psi^2)^2}+\frac{(4-\eta_{\Psi})}{12\pi^2(1+m_\Psi^2)^3}-\frac{1}{12\pi^2(1+m_\Psi^2)^4}\right] - g \,\frac{4-\eta_a+\eta_{N}}{4\pi} \, , \\
    \eta_{\Psi} &= e^2 \left(\frac{5-\eta_a}{80\pi^{2}(1+m_{\Psi}^2)}-\frac{(\eta_{\Psi}-4)(m_{\Psi}^2-1)}{64\pi^2(1+m_{\Psi}^2)^{2}}\right)+ \frac{g(6-\eta_N)}{8\pi} \nonumber \\
    &\quad+\frac{g(231-33\eta_N+280 m_{\Psi}^2-28\eta_N m_{\Psi}^2)}{280\pi (1+m_{\Psi}^2)}+\frac{3g(6-\eta_{\Psi}+34 m_{\Psi}^2-7\eta_{\Psi}m_{\Psi}^2)}{80\pi(1+m_{\Psi}^2)^{2}} \, , \\
    \beta_{m_{\Psi}^2} +2(1-\eta_\Psi)m_{\Psi}^2 &= \frac{(-6+\eta_a)\,e^2\,m_{\Psi}^2}{16\pi^2(1+m_{\Psi}^2)}-\frac{3(5-\eta_{\Psi})\,e^2\,m_{\Psi}^2}{40\pi^2(1+m_{\Psi}^2)^2}+\frac{2g\,m_{\Psi}^2\left(\eta_{N}(18+35 m_{\Psi}^2)-42(3+5 m_{\Psi}^2)\right)}{105\pi(1+m_{\Psi}^2)} \nonumber \\
    &\quad +\frac{g\,m_{\Psi}^2\left(\eta_{\Psi}-6-14 m_{\Psi}^2+3\eta_{\Psi}m_{\Psi}^2\right)}{5\pi(1+m_{\Psi}^2)^2} \, ,
\end{align}
\end{subequations}
where $N_f$ is the number of fermions, and additionally,
\begin{equation}
    \eta_N = \frac{\beta_g - 2g}{g} \, 
\end{equation}
is the anomalous dimension for Newton's coupling. To extract the photon anomalous dimension, we projected onto the transverse two-point functiion.
\end{widetext}

\bibliography{references.bib}

\end{document}